# M-DASH: A Multifunctional Testbed for Hetero-Assembly of Mixed-Dimensional van der Waals Materials

Suman Dolai, Ayub Sekh, Mousumi Pramanik, Shibesh Pramanik, Bhavesh Chamaria, Naveen Singh, Rishi Maiti*

Department of Physics, Indian Institute of Technology Guwahati, Guwahati, India

*rmaiti@iitg.ac.in

## Abstract

Van der Waals (vdW) heterostructures offer unprecedented opportunities for integrating materials with distinct structural and electronic characteristics without the stringent lattice-matching constraints associated with conventional epitaxial growth, enabling access to diverse material combinations and emergent physical phenomena. Extending this capability beyond conventional two-dimensional (2D) material stacking to mixed-dimensional heterostructures, however, requires versatile assembly platforms that can accommodate diverse material dimensionalities, geometries and surface architectures. Here, we introduce M-DASH (Mixed-Dimensional Assembly System for Heterostructures), a multifunctional dry-transfer testbed designed to expand deterministic material assembly across the 0D–3D dimensional spectrum. The platform integrates proportional–integral–derivative (PID)-controlled heating, vacuum-assisted substrate fixation and real-time force monitoring to enable controlled transfer of fragile 2D materials onto diverse material and device architectures. Its assembly performance is evaluated in terms of transfer success rate (97%), placement accuracy ($0.63 \pm 0.11$ µm) and cycle-to-cycle repeatability, demonstrating reliable and reproducible material integration. We showcase its versatility through the hetero assembly of 2D materials with Au nanoparticles (0D), CuO nanowires (1D), other 2D materials and bulk substrates, including $SiO_2$, Au and Ag (3D), while preserving flake integrity and achieving conformal coverage of nanowires with diameters of approximately 200 nm. Beyond material hetero-assembly, M-DASH enables direct integration of 2D materials with diverse electronic and photonic device structures including microdisc arrays, waveguide grating couplers and microring resonators. By extending deterministic dry transfer beyond conventional 2D–2D stacking, M-DASH establishes an accessible and versatile experimental testbed for investigating interfacial device physics, exploring emergent phenomena and realizing multifunctional optoelectronic and photonic architectures based on mixed-dimensional vdW heterostructures.

## 1. Introduction

Mixed-dimensional van der Waals (vdW) heterostructures have emerged as a transformative platform in modern materials science and device engineering by decoupling heterogeneous integration from the rigid constraints of conventional covalent epitaxy [1-4]. Unlike traditional 3D–3D heteroepitaxy, which often requires strict lattice matching, compatible crystal symmetries, and high-temperature processing that can introduce misfit dislocations, Fermi-level pinning, and severe thermal-expansion stress [5], non-covalent vdW coupling allows atomically thin two-dimensional (2D) crystals to interface seamlessly with zero-dimensional (0D) nanoparticles/quantum dots, one-dimensional (1D) nanowires/nanotubes, and three-dimensional (3D) bulk semiconductors [4,5]. By providing self-passivated, dangling-bond-free interfaces and enabling low-temperature transfer or direct assembly routes, mixed-dimensional vdW architectures preserve strict thermal budgets essential for back-end-of-line (BEOL) compatibility and monolithic 3D integration while unlocking abrupt density-of-states transitions and highly tunable interfacial physics for next-generation electronic, photonic, and energy-harvesting devices.

Despite the structural versatility of mixed-dimensional vdW heterostructures, their practical integration remains hindered by substantial transfer and interface-engineering challenges. Unlike all-2D stacks where atomically flat planes naturally conform, transferring ultrathin 2D crystals onto non-planar 0D quantum dots, 1D nanowires, or patterned 3D substrates introduces abrupt topographical discontinuities that induce localized strain, wrinkling, air-pocket formation, and mechanical tearing. Furthermore, conventional wet- and polymer-assisted transfer methods frequently leave behind organic residues and trapped moisture, while surface roughness, native oxides, and dangling bonds on non-2D counterparts promote Fermi-level pinning and interfacial carrier scattering [6,7]. Compounded by adhesion mismatches during mechanical pickup/release and the high susceptibility of air-sensitive 2D layers to ambient or chemical degradation, achieving bubble-free, residue-free, and wafer-scale deterministic hetero-assembly without exceeding strict thermal budgets continues to be a primary bottleneck for reproducible high-performance devices [7,8].

Earlier dry transfer set-ups were built mainly for deterministic stacking of 2D materials [9,10]. Castellanos-Gomez et al. [11] introduced all-dry deterministic transfer with a viscoelastic stamp and used it for layered heterostructures and suspended 2D membranes. Zhao et al. [12] built a transfer set-up for under €900 to place InSe across pre-patterned Au electrodes and encapsulate it in hexagonal boron nitride (hBN). Buapan et al. [13] added PID-controlled heating and an optional inert-atmosphere enclosure, and assembled hBN-encapsulated graphene and $MoS_2$ and a $MoS_2$/hBN/graphene tunnelling stack. In these systems the stamp is positioned by hand, flakes are picked by eye and the lamination load is not measured. None of them was demonstrated with nanoparticles or raised nanowires.

A related line of work has sought to reduce the area over which the polydimethylsiloxane (PDMS) stamp touches the substrate, because a flat stamp also presses on neighbouring flakes and finished structures. Dome-shaped PDMS stamps confine the first contact to a small region at the apex [14,15]. Hemnani et al. [16] developed a 2D material printer in which a micro-stamper locally bends a PDMS film to press only the selected flake onto the target, giving virtually cross-contamination-free placement, even on silicon photonic chips. Lens-shaped stamps, formed on or with an optical lens, provide a curved surface whose contact front can be advanced gradually across the flake [17].

Several research groups have also worked towards automated transfer using various force and motion sensors. Chen et al. [18] combined a force-sensing tungsten probe with machine-learning flake selection to place graphite flakes on etched silicon columns. Onodera et al. [19] used a curved poly(vinyl chloride) (PVC)/PDMS stamp to transfer flakes onto grooved and perforated silicon. Li et al. [20] used machine vision and motorized stages to build twist-controlled graphene/hBN stacks, and other robotic and large-area stamping methods have been reported [21-23]. However, the development of a versatile, cost-effective transfer platform capable of integrating diverse low-dimensional materials across a broad range of dimensionalities within a single system remains an unmet need.

In this work, we built the Mixed-Dimensional Assembly System for Heterostructures (M-DASH) to assemble diverse heterostructures (Fig. 1) on a single manual platform costing less than US$1,000. During stacking, a spring-coupled force sensor provides real-time monitoring of the load. This is particularly useful when placing flakes over fragile features such as nanoparticles and nanowires, where the applied load needs to be kept low. A PID controller brings the substrate to the lamination temperature of 80 °C within ~3 min and holds it within ±2 °C, while a vacuum chuck keeps the target in place. The load rises to a peak of ~280 mN during lamination, flakes are placed with an accuracy of 0.63 ± 0.11 µm, and thickness classes

are assigned with a balanced accuracy of 93.4%. Before transfer, a machine-learning workflow uses optical micrographs to select exfoliated flakes according to their thickness. We used GaSe as the common 2D layer to test the same transfer procedure across different target geometries. We assembled GaSe with Au nanoparticles (0D), CuO nanowires (1D), $MoS_2$ flakes (2D), and $SiO_2$, Au and Ag substrates (3D). We also placed GaSe flakes on microdisc arrays and silicon-photonic structures, and fabricated photodetectors from transferred stacks. These demonstrations show how a single low-cost platform can support mixed-dimensional assembly and subsequent device fabrication.

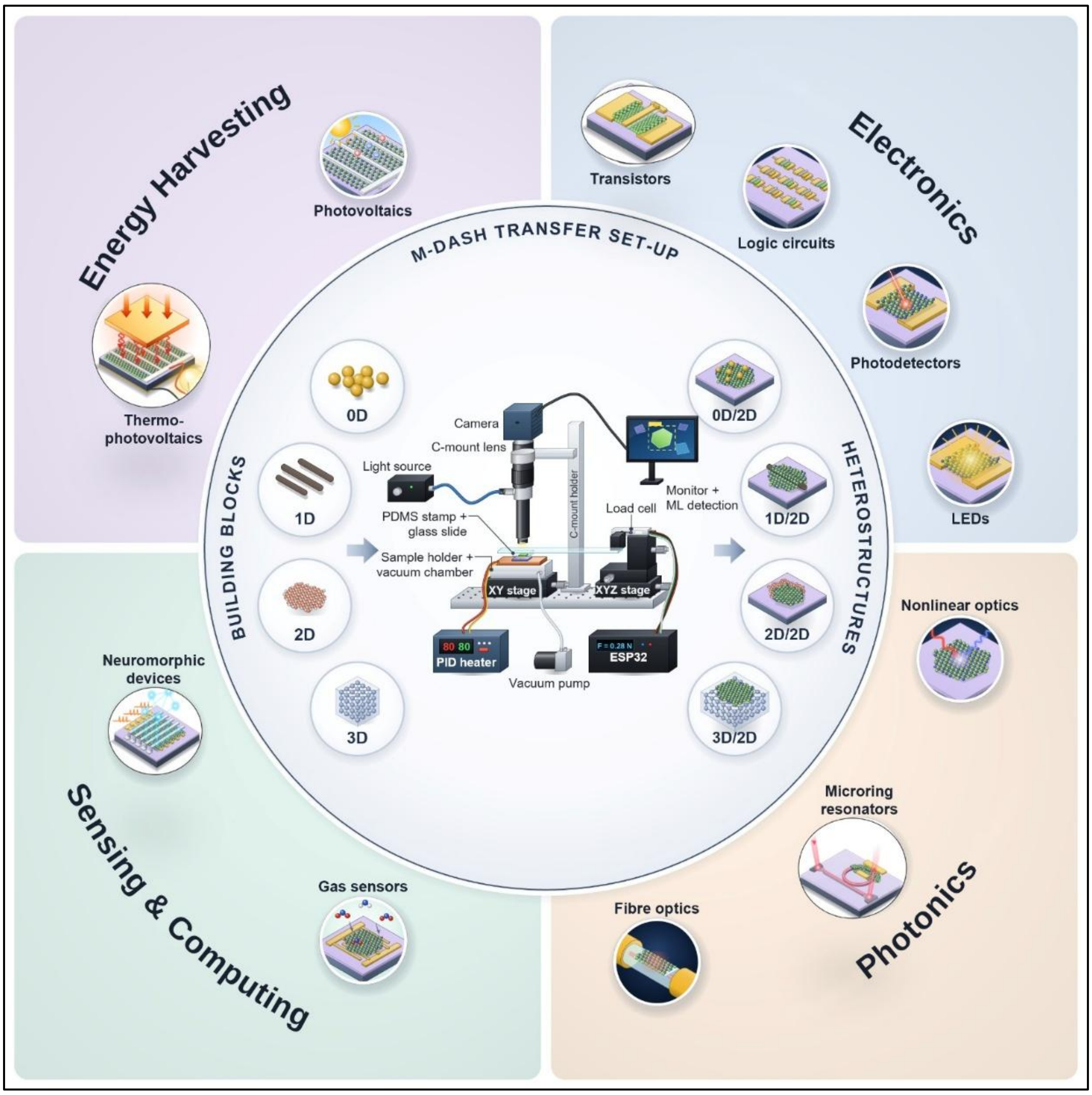

**Fig. 1 | Concept of M-DASH and its application areas.** Building blocks of different dimensionality are assembled with 2D layers on the M-DASH set-up to form mixed-dimensional heterostructures for electronics, photonics, sensing and computing, and energy harvesting applications.

## 2. System design and construction

Each part of M-DASH was chosen to meet a need that arises when 2D flakes are combined with materials of other dimensionalities. The optics need a wide field of view for finding flakes and target features, and enough magnification to align a flake with its target to within a few micrometres. The substrate and the stamp must be positioned precisely and independently of each other, using separate XY and XYZ stages. The substrate holder is designed to reach temperatures of up to 200 °C under PID control and includes a vacuum chuck. To obtain better control during the transfer, we monitor the force on the PDMS stamp in real time so that it can be kept low for fragile nanoparticles and nanowires. Because the same system is used on substrates as different as $SiO_2$ and reflective metal films, the brightness of the illumination must be adjustable, and the optical micrographs must be good enough for flakes to be pre-screened by thickness (Fig. 3a) [24]. Fig. 2 shows the system that we built to meet these requirements. The schematic (Fig. 2a) and the photograph (Fig. 2b) show the main parts and how they are arranged, and the close-up views show the objectives and the vacuum holder (Fig. 2c) and the PDMS stamp, the substrate and the force sensor (Fig. 2d). The circuits of the three lab-built modules are drawn in Fig. 2e–g. The parts used to build the system are listed in Table 1 with their specifications, approximate costs and roles. They fall into two groups. The commercial parts, namely the CMOS camera, the microscope body and optics, the XY and XYZ translation stages and the monitor, take up nearly all of the budget. The rest are modules that we designed and assembled ourselves: the heated vacuum substrate holder with its PID control, the adjustable light source and the force-sensing unit. Most parts in these modules cost only a few dollars each, and the complete system was built for less than US$1,000. Because the lab-built modules are so inexpensive, a laboratory that already owns a suitable microscope and translation stages could add them to its existing set-up at very little extra cost.

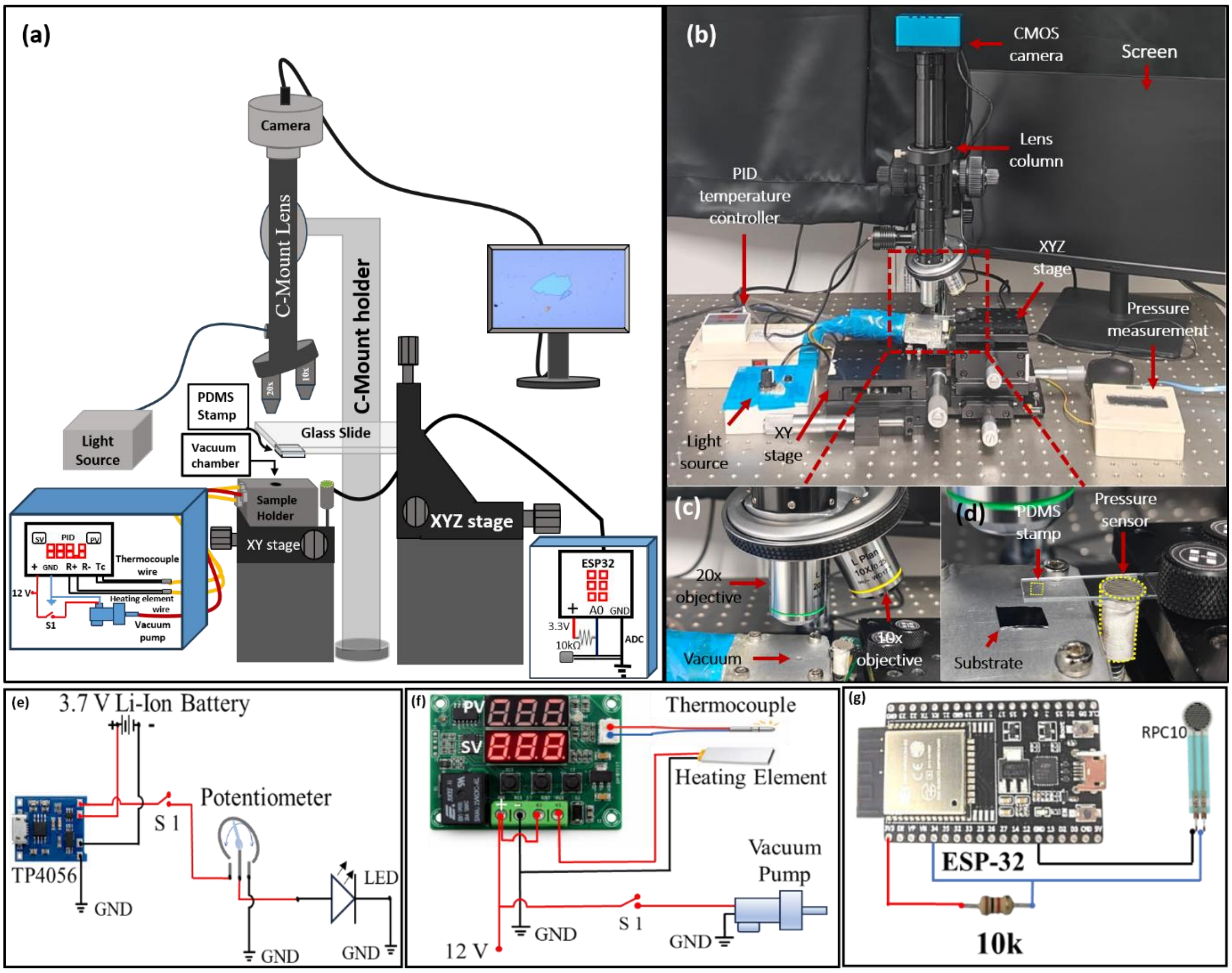

**Fig. 2 | The M-DASH platform. (a)** Schematic and **(b)** photograph of the system. **(c)** Objectives and vacuum holder. **(d)** PDMS stamp, substrate and force (pressure) sensor. **(e–g)** Circuits of the light source (e), heating and vacuum unit (f) and force sensor (g).

**Table 1 | Components and approximate costs of M-DASH**

| Component | Specification/model | Approx. cost (US$) | Function |
| --- | --- | --- | --- |
| *Commercial components* | | | |
| CMOS USB camera | 5 MP, USB output | 50 | Live view of the sample and alignment during flake transfer |
| Microscope body and optics | Basic C-mount lens with 10× and 20× objectives | 250 | Optical inspection and alignment of flakes |
| XY stage (substrate) | Manual precision, two-axis | 250 | Horizontal positioning of the heated sample stage |
| XYZ stage (PDMS stamp) | Manual precision, three-axis | 300 | Vertical and lateral control of the glass slide holding the PDMS stamp |
| Monitor | — | 37 | Real-time video display |
| *Lab-built modules* | | | |
| Vacuum tubing and fitting | Silicone tube and aluminium fitting | 2 | Connects the vacuum pump to the aluminium stage |
| Toggle switches (×3) | DC on/off | 1 | Manual control of PID, vacuum and lighting |
| Voltage regulator | High-wattage, 12 V DC | 3 | Regulated power to the heating and vacuum systems |
| Vacuum pump | 12 V mini diaphragm pump | 5 | Holds the sample by suction |
| Aluminium sample stage | 6 × 6 × 2 cm block with drilled holes | 10 | Custom base for heating and vacuum; holds the substrate |
| Cartridge heater | 12 V, 90 W (6 × 60 mm) | 2 | Localized heating for hot pick-up |
| K-type thermocouple | PID-compatible | 1 | Real-time temperature measurement |
| PID controller | Digital, with SSR output | 3 | Maintains the set temperature of the heater |
| Solid-state relay (SSR) | 20 A | 2 | Switches the heater according to the PID signal |
| Electronics enclosure | 15 × 15 cm plastic box | 2 | Houses the circuitry |
| Thermal paste | Purchased from Amazon | 1 | Fills the gap between the heater and the sample stage |
| Force sensor | RP-C10-LT | 2 | Measures the load during lamination |
| Data logger | ESP32 | 2 | Reads the force-sensor output |
| Light source | LED | 5 | Illuminates the specimen |

## 2.1 Optical column, illumination and stages

The optical column is held on a C-mount holder above the two stages (Fig. 2a). It combines a zoom lens (0.7–4.5×) with two interchangeable objectives, 10× and 20× (Fig. 2c). The 10× objective gives a wide view for surveying stamps and substrates and for picking out suitable flakes, and the 20× objective is used for the final alignment of a flake with electrodes or photonic structures. A 5 MP CMOS camera at the top of the column streams live video to a monitor, which the operator watches throughout the transfer. The substrate and the stamp are moved independently. The substrate holder sits on a manual two-axis XY stage, which sets the horizontal position of the target. The glass slide carrying the PDMS stamp is fixed to a manual three-axis XYZ stage, which gives lateral control of the stamp and lowers it onto the substrate (Fig. 2a,b). Because the two motions are separate, the target can first be brought under the flake and the stamp then lowered while the substrate stays fixed on the vacuum holder. We built the light source ourselves instead of buying one, because a single fixed brightness does not suit every sample. Flake contrast depends strongly on the substrate [24]. Reflective metal films easily saturate the camera, whereas thin flakes on $SiO_2$ or on the PDMS stamp look faint, especially in the smaller and darker field of view of the 20× objective. The source is an LED driven by a current-limited circuit with adjustable output (Fig. 2e). In this circuit, a 3.7 V Li-ion battery with a TP4056 charging module supplies the LED through a switch (S1) and a potentiometer, which the operator turns to set the brightness.

## 2.2 Substrate heating and vacuum fixation

The substrate holder has two jobs: it heats the sample and it holds it still. It is made from an aluminium block (6 × 6 × 2 cm) with drilled holes and is mounted on the XY stage (Fig. 2c). In the low-cost set-up, heat comes from a cartridge heater in an aluminium block under PID control. A single 12 V, 90 W cartridge heater (6 × 60 mm) inside the block is enough, because the transfer needs only moderate temperatures, with lamination carried out at 80 °C. Thermal paste fills the gap between the heater and the aluminium so that heat passes readily into the holder. A K-type thermocouple measures the temperature of the holder and feeds an inexpensive digital PID controller, which switches the heater through a 20 A solid-state relay (SSR) to keep the set temperature (Fig. 2f). A 12 V regulator supplies the heating and vacuum circuits, and three toggle switches turn the PID controller, the vacuum pump and the light source on and off by hand. The control electronics fit in a 15 × 15 cm plastic enclosure (Fig. 2a,b). For vacuum fixation, a port at the centre of the top plate of the holder is connected through silicone tubing and an aluminium fitting to a 12 V mini diaphragm pump (Fig. 2a,f). When the pump is running, suction holds the substrate down without any adhesive, so it does not move while the stamp is pressed onto it and peeled away. The holder reaches 80 °C within ~3 min (Fig. 3g) and stays within ±2 °C of the set point. When the heater is switched off, the holder cools on its own (Fig. 3h), and this cooling is used to release the flake from the stamp (Fig. 3h–l).

## 2.3 Force-monitoring unit

In our initial trials, made without a force read-out, the glass slide holding the PDMS stamp broke when it was pressed too hard. In manual transfer, the force applied to the stamp is normally judged by eye, which is user dependent. We wanted a direct reading instead, because the force has to be large enough to bring the flake into full contact with the target but small enough not to crack the glass slide or damage a fragile nanowire. The force-monitoring unit (Fig. 2d) uses a thin-film force-sensitive resistor (RP-C10-LT) mounted on a compression spring beneath the free end of the glass slide, beside the substrate holder. As the stamp is lowered, the slide presses on the spring and the load on the sensor rises. The sensor forms a voltage divider with a 10 kΩ resistor on the 3.3 V supply of an ESP32 microcontroller, and the divider voltage is read by an analogue input (A0) of the ESP32 (Fig. 2a,g). The reading is displayed in real time, so the operator can watch the load change while lowering the stamp. The spring also adds compliance, which protects the glass slide from cracking. Because the sensor sits beside the stamp rather than in line with it, it measures only the share of the load carried by the spring and not the full force between the stamp and the substrate. The reading is therefore a relative measure of loading. It still gives the operator a number to work with, and it is the basis of the force traces recorded during lamination (Fig. 3g,h). The sensor and the microcontroller together add only a few dollars to the cost of the system (Table 1).

## 3. Results and discussion

### 3.1 Flake search using a machine-learning model

One of the major issues in 2D material transfer is the accurate selection of flakes before the transfer, since the electronic and optical properties depend strongly on flake thickness. So far, flakes have mostly been identified by the naked eye of the operator, which makes the process non-uniform and difficult to scale [25-27]. While atomic force microscopy (AFM) and Raman measurements can be made after the transfer, real-time information on flake thickness and uniformity is needed beforehand. A machine-learning-based flake search can find flakes of the desired thickness and uniformity, remove operator-to-operator variation and reduce non-uniformity in device performance. To bring this capability to M-DASH, we built a two-step machine-learning workflow that classifies flakes by thickness from optical microscopy images (Fig. 3a). In the first step, a single-class YOLOv8n-seg network outlines every flake in the image, regardless of thickness [28]. In the second step, each outlined flake is described by colour statistics in the RGB, HSV and CIELAB colour spaces and by its red, green and blue contrast against the surrounding substrate. We included the contrast because the appearance of a thin flake depends on its optical response relative to the substrate, not on its absolute brightness [24]. A support vector machine with a radial basis function kernel (RBF-SVM) [29] then puts the flake into one of four classes, C1–C4. The model was trained on ~300 flakes from 90 micrographs of GaSe on $Si/SiO_2$ (Section 5.4), and AFM on a subset of flakes placed the classes at $\lesssim 10$ nm (C1), 11–25 nm (C2), 26–40 nm (C3) and 41–60 nm (C4). With image-grouped cross-validation, in which all flakes from one micrograph stay in the same fold, the balanced accuracy was 93.4%. The confusion matrix is strongly diagonal (Fig. 3b), with recalls of 0.891, 0.913, 0.963 and 0.967 for C1 to C4. Every mistake is between neighbouring classes, which is what one would expect when a continuous quantity is split into bins, and the thinnest flakes are confused most often: 10.9% of C1 flakes ended up in C2. The classes are still broad. C1 includes every flake thinner than about 10 nm, roughly a dozen GaSe layers or fewer, so the classifier cannot yet tell monolayers or bilayers apart from thicker few-layer flakes. We therefore use it to narrow the search and still confirm the thickness of the chosen flakes by AFM. Connecting it to the live camera of M-DASH would give thickness estimates during alignment.

## 3.2 Flake stamping onto the substrate

Following flake selection, successful hetero-assembly critically depends on controlled lamination and release, governed by the interplay between temperature and applied stamping force. To elucidate their roles in the transfer process, we simultaneously monitored the substrate temperature and applied force while imaging the evolution of the stamp–substrate contact front during a representative transfer of a GaSe flake onto $SiO_2$ (Fig. 3c–l). Initial contact was established at room temperature (25 °C), followed by gradual heating of the substrate to 80 °C over approximately 3 min (Fig. 3g). During this heating stage, the contact front progressively advanced from the stamp edge towards the flake (Fig. 3d), while the applied force remained below ~40 mN. The contact front subsequently traversed the flake under isothermal conditions at 80 °C (Fig. 3e,f), accompanied by a pronounced increase in force to ~280 mN despite no further change in stage height. This force evolution is consistent with the thermal expansion of the PDMS stamp, which increases the effective contact pressure during heating [15]. The progression of the contact front beneath the flake was also optically discernible through changes in its interference colour (Fig. 3f), providing a direct indication of interfacial contact. Following lamination, the heater was switched off, and the applied load was reduced to initiate flake release. During subsequent cooling, the stamp–air interface progressively receded across the flake between approximately 105 and 215 s, as the substrate temperature decreased from ~56 to 43 °C and the applied force declined from ~130 to 40 mN (Fig. 3h–k). The flake remained adhered to the $SiO_2$ substrate following stamp withdrawal (Fig. 3l). This release behaviour is consistent with the reduced viscoelastic adhesion of PDMS at lower peeling rates, allowing adhesion to the target substrate to dominate the interfacial interaction [30]. These observations establish that controlled heating and loading facilitate progressive contact-front propagation during lamination, whereas cooling under reduced load promotes controlled interfacial separation and successful flake release. Based on these measurements, the subsequent transfer experiments were performed using a lamination temperature of 80 °C and a peak applied force of ~280 mN, followed by release during cooling below ~60 °C.

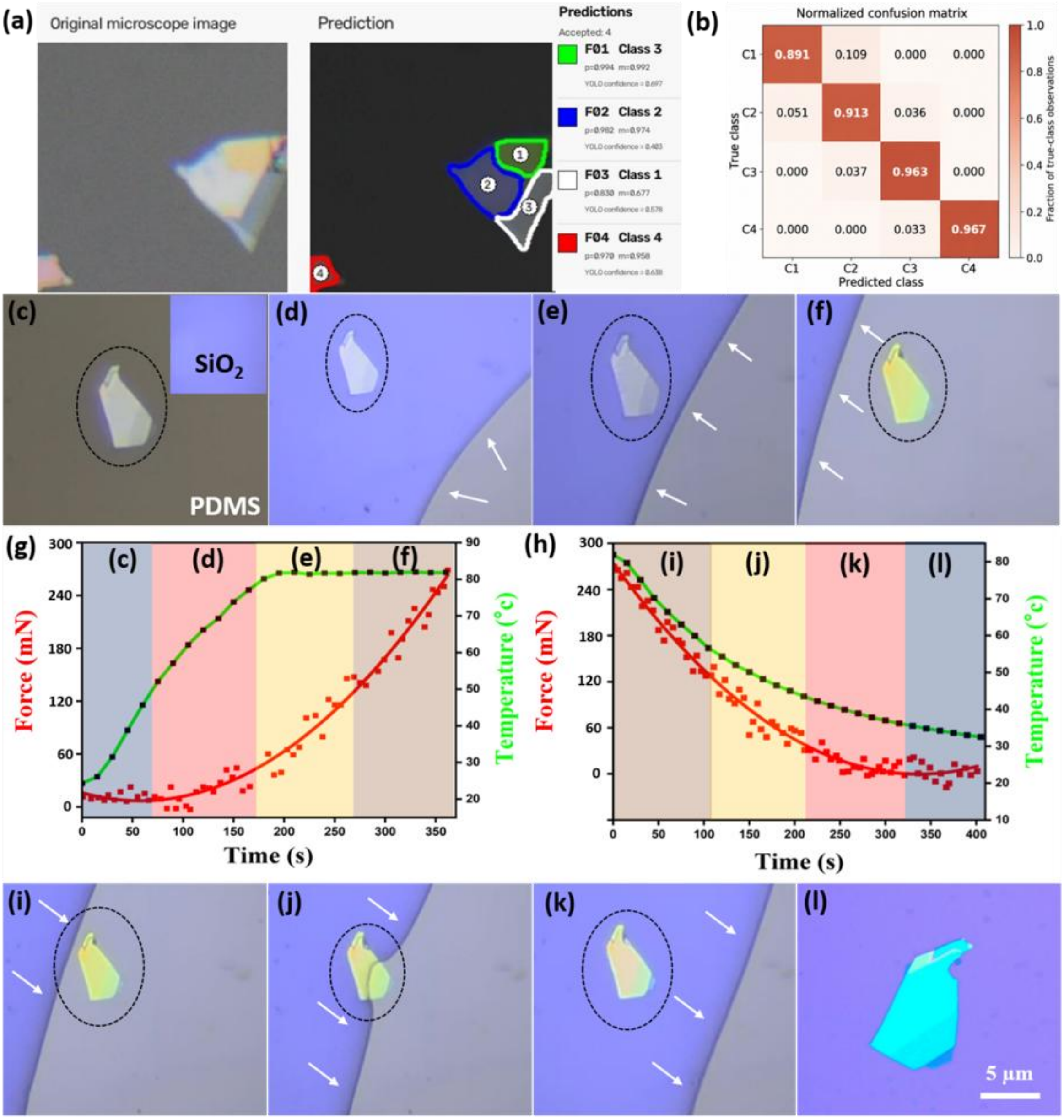

**Fig. 3 | Flake thickness classification and dry-transfer sequence. (a)** Optical micrograph of flakes and the predicted thickness classes. **(b)** Confusion matrix of the classifier. **(c–f)** Optical micrographs during lamination; arrows mark the contact front. **(g,h)** Temperature and force during lamination (g) and release (h); shaded regions correspond to the panels indicated. **(i–l)** Optical micrographs during release, with the flake left on $SiO_2$ (l).

### 3.3 Alignment accuracy, reliability and cleanliness

To assess the placement accuracy of M-DASH, we transferred flakes onto the centre of a cross-shaped alignment mark and measured, on calibrated dark-field micrographs, the distance between the centre of the cross and the centre of the transferred flake. Fig. 4a shows a flake placed at the intersection of the two arms of the cross, and the magnified view in Fig. 4b shows how its position was measured: the flake centre is offset from the cross centre by ~0.82 µm along $x$ and ~0.76 µm along $y$. We repeated this measurement for 20 transfers and plotted the deviation of each flake in $x$ and $y$ around the target centre (Fig. 4c). All 20 flakes plotted in Fig. 4c landed within 1 µm of the target, and the points form a compact cluster, showing that the system places flakes consistently from one transfer to the next. The histogram of the total deviation (Fig. 4d) peaks between 0.55 and 0.60 µm, and 15 of the 20 transfers fall between 0.55 and 0.75 µm. A Gaussian fit to the distribution gives a placement accuracy of 0.63 µm, taken as the centre of the fit, and a precision of ±0.11 µm, taken as its width. These measurements show that M-DASH positions flakes with sub-micrometre accuracy and high repeatability, well within what is needed to place flakes on micrometre-scale electrodes and photonic components.

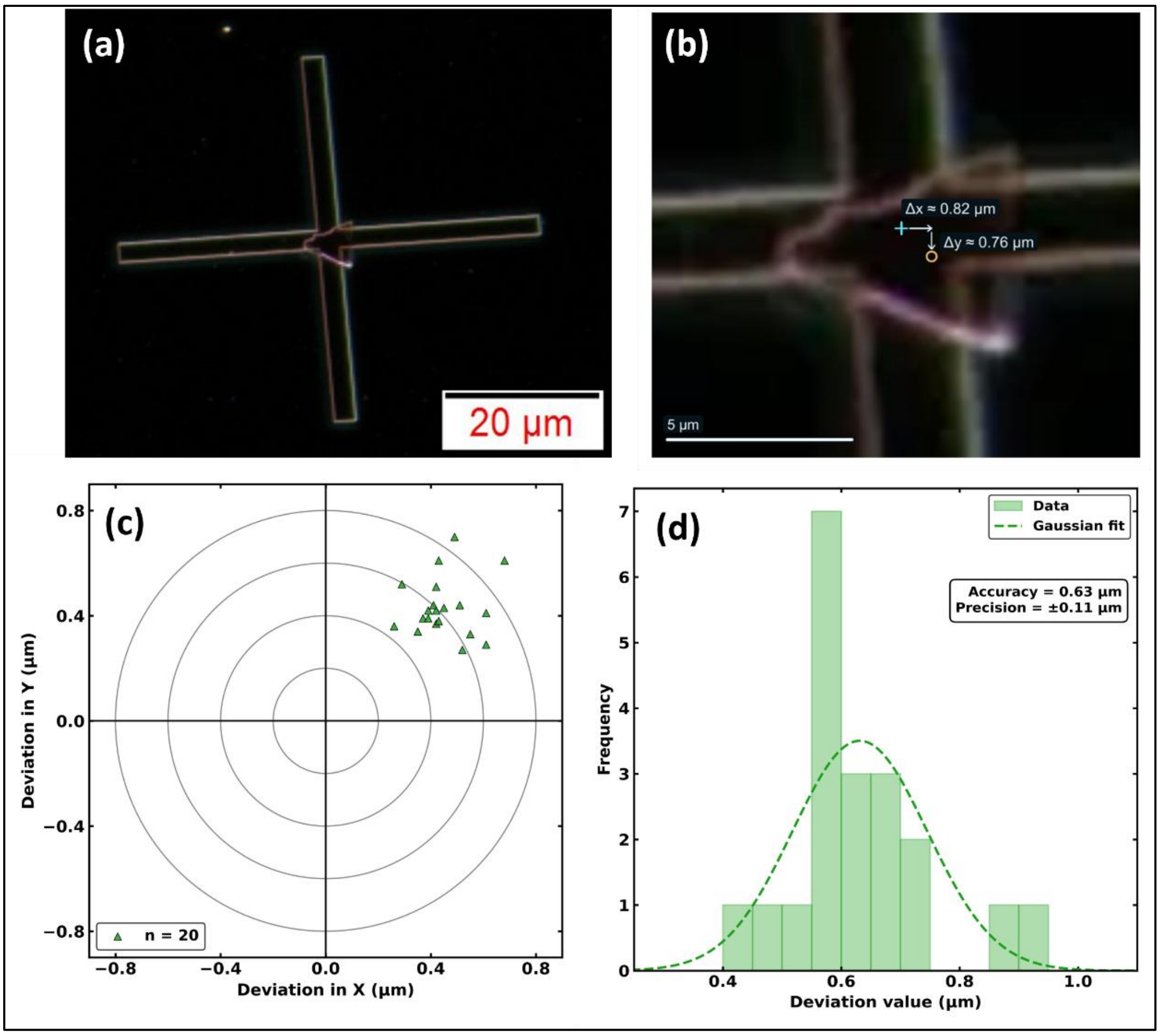

**Fig. 4 | Alignment accuracy of M-DASH. (a)** Dark-field image of a flake on a cross-shaped alignment mark. **(b)** Magnified view showing the offset of the flake from the centre of the mark. **(c)** Deviations of 20 transferred flakes in $x$ and $y$. **(d)** Histogram of the total deviation with a Gaussian fit.

### 3.4 Formation of mixed-dimensional vdW heterolayers

To evaluate the versatility of M-DASH, we explored the integration of a common two-dimensional (2D) material, GaSe, with materials spanning different dimensionalities while maintaining identical lamination conditions. The selected material combinations included Au nanoparticles (0D), CuO nanowires (1D), $MoS_2$ flakes (2D), and bulk dielectric and metallic substrates (3D), providing a range of assembly scenarios with distinct interfacial geometries.

We first explored 0D–2D assembly by transferring GaSe flakes onto Au nanoparticles pre-deposited on a PDMS stamp, followed by their release onto $SiO_2$ [31,32]. This approach allows the nanoparticles to be incorporated directly at the GaSe interface during a single transfer step.

Importantly, the transferred flakes remained intact, with the nanoparticles retained on their exposed surfaces. AFM characterization revealed discrete nanoparticles distributed across an approximately 17 nm thick GaSe flake (Fig. 5a,b), while field-emission scanning electron microscopy (FESEM) confirmed their spherical morphology and diameters of approximately 75–100 nm (Fig. 5c). This demonstrates the ability of M-DASH to incorporate nanoscale objects into a 2D material architecture without requiring a separate assembly step.

Extending the assembly to 1D–2D structures presents a more demanding challenge, as the transferred flake must conform to a narrow, raised structure without tearing or damaging the underlying material [33,34]. To examine this capability, we transferred an approximately 15 nm thick GaSe flake across a pre-selected CuO nanowire supported on $SiO_2$ (Fig. 5d). Despite the substantial height difference between the flake and the underlying nanowire, the GaSe remained continuous and conformed to the nanowire surface, as confirmed by AFM (Fig. 5e). Energy-dispersive X-ray (EDX) elemental mapping further revealed the spatial overlap of Cu from the nanowire with Ga and Se from the overlying flake (Fig. 5f). Notably, the nanowire retained its structural integrity following transfer, highlighting the ability of M-DASH to accommodate fragile and topographically non-planar material architectures.

The versatility of the platform was further demonstrated through conventional 2D–2D heterostructure assembly. A $MoS_2$ flake was first transferred onto $SiO_2$, followed by the deposition of GaSe to form a vertically stacked heterostructure (Fig. 5g). AFM measurements revealed thicknesses of approximately 15 nm and 7 nm for $MoS_2$ and GaSe, respectively, consistent with a combined step height of approximately 22 nm (Fig. 5h). Elemental mapping distinguished the respective Mo–S and Ga–Se distributions, with their spatial overlap confirming the formation of the stacked heterostructure (Fig. 5i). Optical and dark-field imaging further revealed a clean overlap region without discernible bubbles or particulate contamination (Fig. 5g).

Beyond nanoscale material combinations, M-DASH also enabled the transfer of GaSe flakes onto substrates with substantially different surface and optical characteristics, including $SiO_2$, Au and Ag (Fig. 5j–l). The transferred flakes remained continuous, without visible tearing or folding, across both dielectric and metallic surfaces. Although the optical contrast varied considerably with the underlying substrate, ranging from well-defined contrast on $SiO_2$ to a comparatively faint outline on Ag, the same transfer conditions were effective across all three substrates.

We also varied the lamination temperature and time; the results are given in Supplementary Note 1 and Table S1.

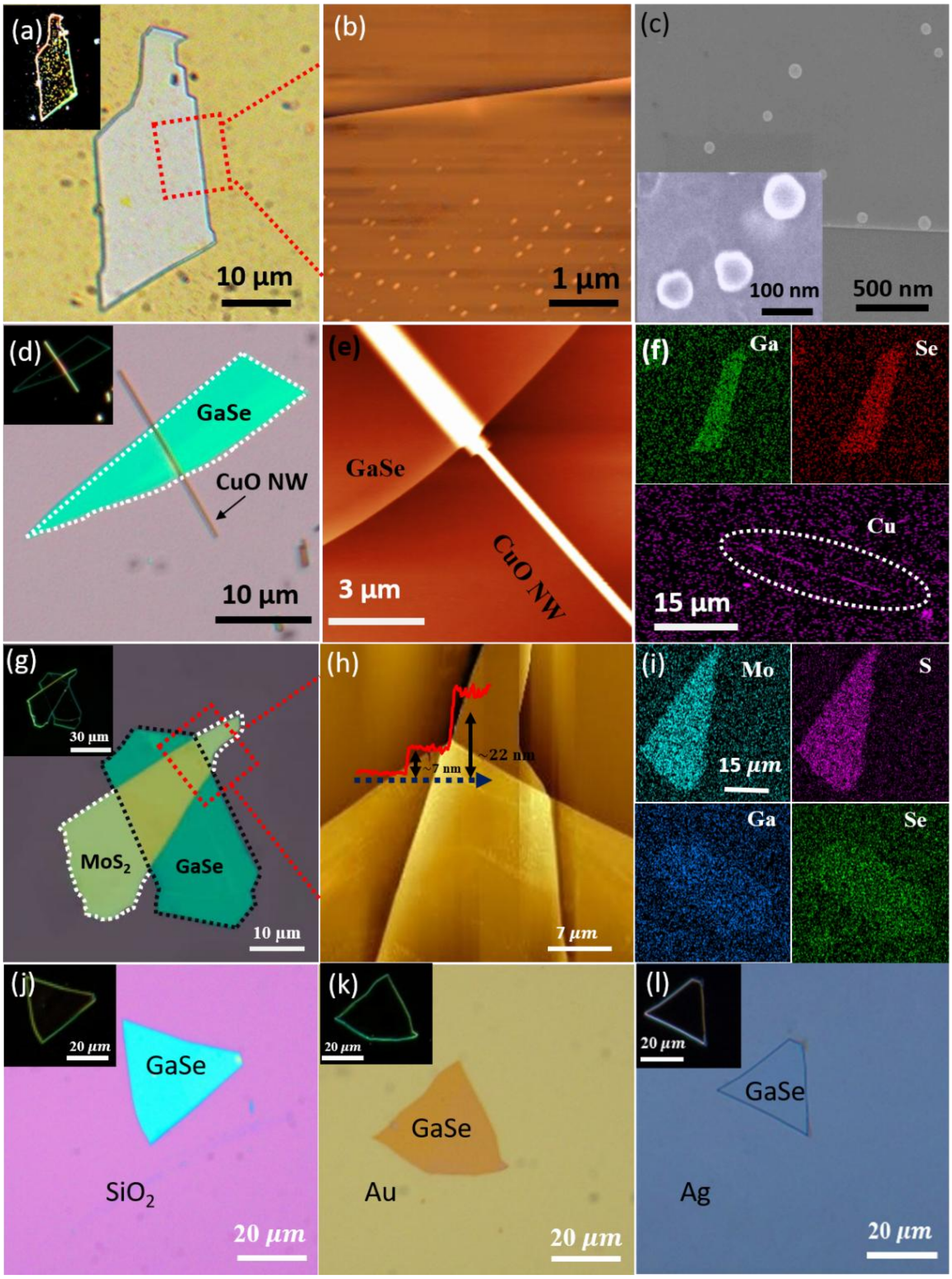

**Fig. 5 | GaSe heterostructures with materials of different dimensionality. (a–c)** Optical, AFM and FESEM images of Au nanoparticles on GaSe. **(d–f)** Optical image, AFM image and EDX maps of GaSe

on a CuO nanowire. **(g–i)** Optical image, AFM image and EDX maps of GaSe on $MoS_2$. **(j–l)** Optical images of GaSe on $SiO_2$, Au and Ag.

### 3.5 From transferred stacks to optoelectronic devices

A stack that looks clean under the microscope is only useful if current can flow through its interfaces. To check this, we made three photodetectors from stacks built with M-DASH. In each, the flakes were transferred on top of the pre-patterned source and drain electrodes, and current–voltage ($I$–$V$) curves were measured in the dark and under illumination (Fig. 6). The device fabrication steps, illustrated in Fig. 6a, are (i) fabrication of the source and drain electrodes, (ii) stamping of the 2D flake or heterostructure and, for the encapsulated device, (iii) encapsulation with hBN to passivate the surface [35,36]. In the first device, an hBN-encapsulated GaSe flake (Fig. 6d), the dark current stayed at the picoampere level (~2 pA at −3 V). Under illumination, the current increased to ~3 nA, a photo-to-dark current ratio (PDCR) of ~$10^3$ (Fig. 6g). The $I$–$V$ curves are nearly symmetric, as expected for a photoconductor with two similar contacts. In the second device, a $1T'$-$MoTe_2$/GaSe heterojunction, the two flakes overlap inside the channel, so the current has to cross the vdW interface (Fig. 6c). Here the dark current is asymmetric, roughly ten times larger at −5 V than at +5 V, which suggests a rectifying interface [37]. Illumination raised the current by about two orders of magnitude, giving a PDCR of ~$10^2$ at −5 V (Fig. 6f). The third device turned the mixed-dimensional idea into an actual junction. A single CuO nanowire is connected to a $MoS_2$ flake, with the source on the $MoS_2$ and the drain on the nanowire, so the current must pass through the 1D/2D junction (Fig. 6b) [33,34]. Under illumination, the current at −5 V went from ~70 pA to ~0.8 nA, a PDCR of ~10 (Fig. 6e). Every device showed a clear photoresponse, confirming that M-DASH produces electrically functional interfaces.

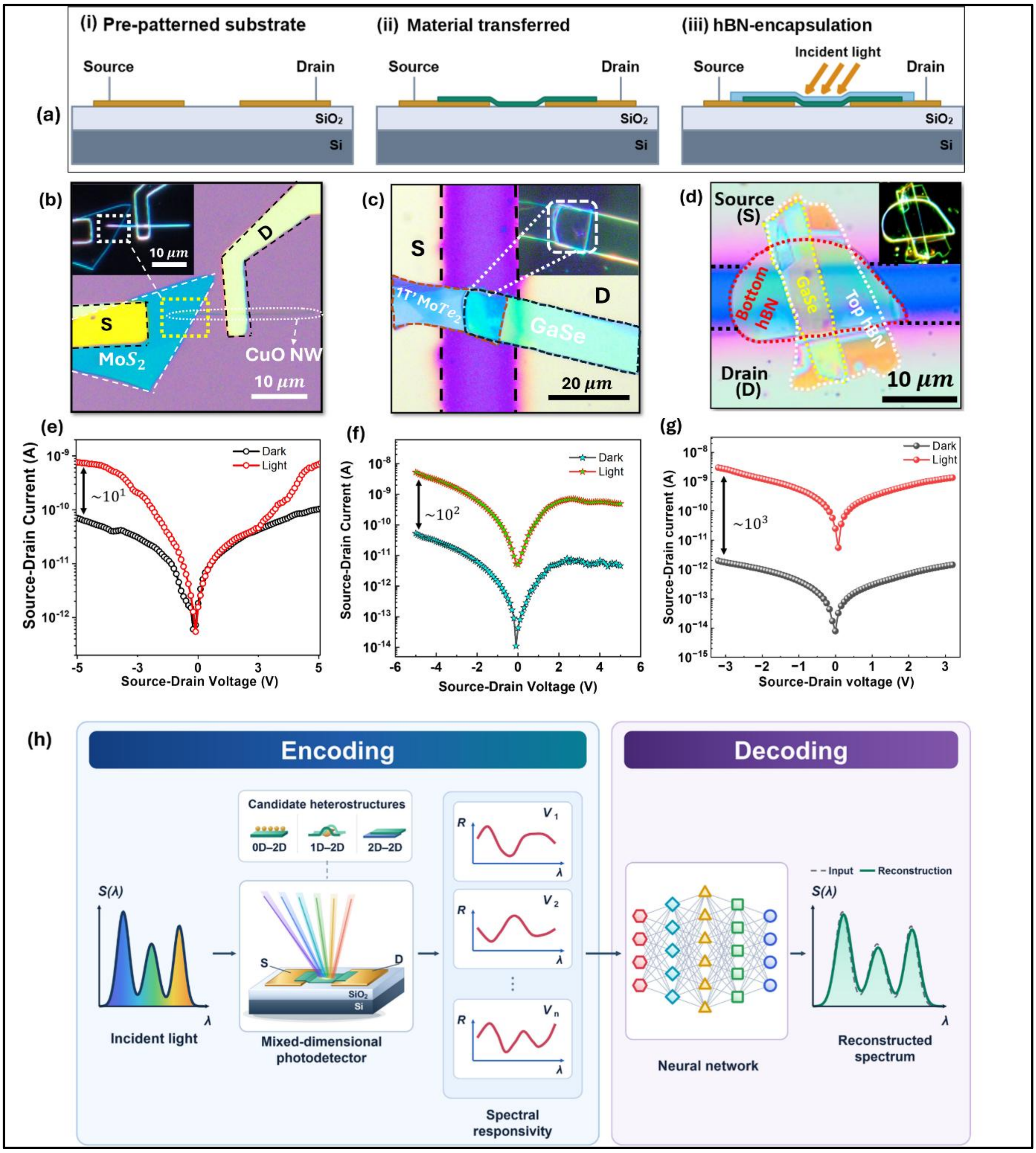

**Fig. 6 | Photodetectors fabricated with M-DASH. (a)** Fabrication steps. **(b–d)** Optical micrographs of the $MoS_2$/CuO-nanowire (b), 1T′-$MoTe_2$/GaSe (c) and hBN-encapsulated GaSe (d) devices. **(e–g)**

Corresponding $I–V$ curves in the dark and under illumination. **(h)** Concept of a computational spectrometer based on a mixed-dimensional photodetector.

## 3.6 Mixed-dimensional heterostructures for computational spectral encoding

Beyond conventional photodetection, mixed-dimensional heterostructures offer an opportunity to develop compact computational spectrometers by exploiting their broadband optical response and electrically tunable photoresponse [38,39]. The integration of materials with different dimensionalities and electronic structures provides access to complementary optical absorption characteristics, potentially extending the spectral sensitivity beyond that of individual constituent materials. More importantly, the interfacial charge transfer, band alignment and carrier transport across the heterostructure introduce additional degrees of freedom for modulating the photogenerated electrical response [40]. This combination of broadband spectral sensitivity and externally tunable photoresponse provides a basis for encoding incident spectral information into distinguishable electrical signals.

The underlying concept of computational spectral reconstruction is illustrated schematically in Fig. 6h. Unlike conventional spectrometers that rely on dispersive or wavelength-selective optical components, this approach utilizes the heterostructure itself as a spectral encoder, with computational algorithms performing the subsequent spectral reconstruction [41]. The encoding process involves two principal steps. First, a spectral response matrix is established by measuring the photoresponse of the heterostructure over the wavelength range of interest under different external perturbations, such as applied electric field, gate voltage or mechanical strain [39,42]. Each perturbation modifies the carrier distribution, interfacial charge transfer or transport characteristics, thereby generating a distinct photoresponse spectrum. Collectively, these responses form an encoding matrix in which each wavelength is represented by a characteristic set of electrical response values. The degree of spectral distinguishability between these response signatures determines the effectiveness of the encoder.

In the second step, an unknown incident optical signal is introduced, and its photoresponse is measured under the same set of external perturbation conditions used to establish the response matrix. The resulting measurement vector represents the encoded information of the unknown spectrum. A computational reconstruction algorithm then estimates the incident spectral distribution by solving the corresponding inverse problem. Depending on the properties of the response matrix and measurement noise, suitable approaches may include regularized least-squares reconstruction, non-negative least squares, sparse optimization or machine-learning-based algorithms. Thus, the spectral information is recovered computationally from the electrically encoded response without requiring a conventional dispersive optical system.

The principal advantage of employing mixed-dimensional heterostructures as spectral encoders lies in the complementary roles of their constituent materials. While the broader optical absorption characteristics of the constituent materials establish the accessible spectral bandwidth, interfacial electronic coupling and the tunable transport properties of the low-dimensional components provide additional control over the photoresponse. Consequently, external perturbations can generate multiple distinguishable response signatures from a single detector architecture, effectively increasing the information content available for spectral reconstruction. Furthermore, the freedom to combine materials of different dimensionalities offers a flexible route to engineering the spectral response, enabling the selection of constituent materials and heterostructure configurations according to the desired operating wavelength range and encoding characteristics.

This approach therefore transforms mixed-dimensional heterostructures from broadband photosensitive devices into multifunctional optoelectronic platforms capable of both light detection and computational spectral analysis. By combining material-level spectral engineering, electrically reconfigurable response and computational reconstruction, the M-DASH-enabled heterostructure platform provides a potential pathway towards compact, miniaturized and application-specific computational spectrometers.

### 3.7 Integration of 2D layers onto planar and non-planar photonic structures and circuits

The integration of vdW materials with photonic structures offers a versatile route towards hybrid optoelectronic platforms that combine the distinctive optical and electronic properties of layered materials with the light-confinement and manipulation capabilities of integrated photonics. Such integration opens opportunities for developing a broad range of free-space and on-chip photonic devices, including light sources [43], optical modulators and photodetectors. However, incorporating 2D materials into existing photonic architectures remains challenging. Conventional approaches based on direct material growth often require elevated processing temperatures, whereas large-area transfer techniques typically involve chemical processing, substrate removal and subsequent lithographic patterning and etching. These additional fabrication steps increase process complexity and can compromise the integrity of prefabricated photonic components. In this context, deterministic dry transfer offers an attractive alternative by enabling the selective placement of vdW materials onto predefined photonic structures without exposing the underlying devices to aggressive chemical processing or additional high-temperature fabrication steps [14,16]. Previous studies have demonstrated the potential of this approach for integrating 2D materials with silicon and silicon nitride photonic platforms [44], including on-chip photodetectors [45,46] and optical modulators [47,48]. Nevertheless, reliable placement of fragile 2D flakes onto localized photonic components, particularly those with non-planar surface topographies, remains an important challenge.

To examine this capability, we first demonstrated the integration of GaSe flakes with arrays of circular and square microdiscs, each approximately 4–5 µm wide and 60 nm high. The transferred flakes extended across multiple microdiscs, covering approximately 20 circular and 12 square structures, and remained continuous apart from a local crease and small tear at one edge (Fig. 7a,c). AFM characterization further revealed that the flakes conformally followed the underlying disc topography, including their edges (Fig. 7a,c, insets), demonstrating the ability to transfer 2D materials across arrays of closely spaced, raised structures. We subsequently extended the integration to prefabricated photonic circuits, where GaSe flakes measuring only a few micrometres were selectively positioned onto individual photonic components. These demonstrations included waveguides, grating couplers and microring resonators (Fig. 7b,d–f). Importantly, the transferred flakes remained intact and localized over their intended structures, without discernible damage to the underlying photonic components or neighbouring circuit elements. AFM imaging confirmed that the flakes accommodated the surface topography of the waveguides and grating structures (Fig. 7d–f, insets).

These results demonstrate that M-DASH enables deterministic integration of 2D materials onto both planar and topographically structured photonic architectures, extending dry-transfer capabilities beyond conventional planar substrates. The ability to position layered materials directly onto localized photonic components provides a versatile fabrication route for hybrid free-space and on-chip photonic devices, where material selection, placement and interface engineering can be tailored to the desired optical functionality.

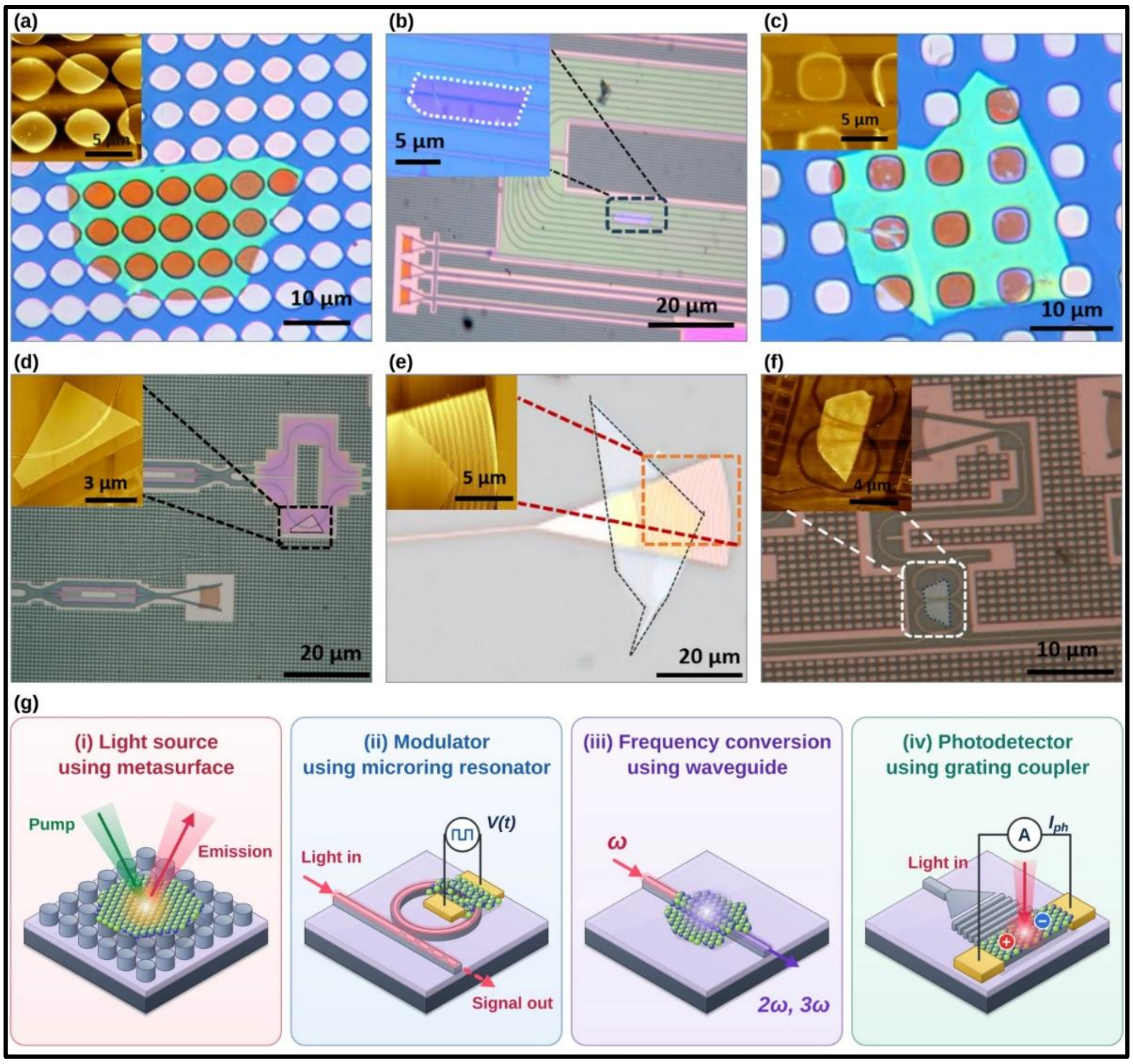

**Fig. 7 | Heterogeneous integration of layered materials on photonic structures and circuits. (a–f)** GaSe flakes on circular microdiscs (a), a waveguide section of a photonic chip (b), square microdiscs (c), a Si waveguide (d), a grating coupler (e) and a microring resonator (f). Insets in a and c–f are AFM images. **(g)** Proposed applications: (i) light source, (ii) modulator, (iii) frequency conversion and (iv) photodetector.

## 4. Conclusion

In conclusion, we have developed M-DASH (Mixed-Dimensional Assembly System for Heterostructures), a low-cost, multifunctional dry-transfer testbed that extends deterministic material assembly beyond conventional 2D–2D stacking towards heterostructures spanning the 0D–3D dimensional spectrum. The platform integrates several key features, including PID-controlled heating for controlled thermal release and transfer, vacuum-assisted substrate fixation for stable positioning of substrates with different geometries, and real-time force monitoring to provide better control during flake contact and release. This combination offers a versatile and accessible approach for assembling fragile two-dimensional materials with diverse material systems, surface geometries and prefabricated device architectures, without requiring complex or expensive transfer infrastructure.

The versatility of M-DASH is demonstrated through the integration of 2D materials with Au nanoparticles, CuO nanowires, other 2D materials and bulk substrates, confirming its compatibility with material systems spanning different dimensionalities. These assemblies establish that the platform can accommodate both planar surfaces and substrates containing discrete nanoscale features while maintaining flake integrity. Furthermore, the successful transfer of flakes onto microdisc arrays, waveguide grating couplers and microring resonators demonstrates its potential for heterogeneous integration with structured photonic platforms. Beyond assembly demonstrations, we fabricated functional photosensitive devices for next-generation intelligent sensing, including encapsulated 2D-flake photodetectors and 2D/2D and 2D/1D heterojunction devices, validating the applicability of the platform for device fabrication. The combination of complementary material properties and externally tunable photoresponses further provides a pathway towards developing spectrally distinguishable detector responses for computational spectral encoding and reconstruction.

In addition to its material assembly capabilities, we introduce an image-based machine-learning workflow for automated identification and thickness classification of exfoliated flakes, achieving a balanced accuracy of 93.4%. This approach reduces the manual effort associated with identifying suitable flakes and provides an opportunity to integrate data-driven material selection into the hetero-assembly workflow. Together, these demonstrations establish M-DASH not merely as a dry-transfer apparatus, but as an adaptable experimental testbed connecting intelligent flake identification, mixed-dimensional material assembly, optoelectronic device fabrication and heterogeneous photonic integration. Its relatively simple architecture and low-cost implementation make it particularly attractive for research laboratories with limited infrastructure seeking to explore emerging mixed-dimensional heterostructures and their device applications.

Looking ahead, we envision evolving M-DASH towards a more autonomous and intelligent material-assembly platform by incorporating robotic-arm-assisted flake stacking and automated transfer capabilities. Integration with machine-learning-based flake identification could enable automated selection, positioning and transfer of suitable flakes according to the material and geometrical requirements of a target device. Further development towards application-directed assembly protocols and controlled self-assembly could reduce operator dependence, improve placement consistency and enhance device-to-device reproducibility. Such developments would be particularly valuable for fabricating reproducible heterostructure arrays and scaling mixed-dimensional assembly towards practical applications. Ultimately, M-DASH provides a foundation for transitioning conventional manual dry-transfer techniques into intelligent, adaptable and scalable hetero-assembly workflows for next-generation optoelectronic and photonic technologies.

# 5. Methods

## 5.1 Materials and exfoliation

Bulk crystals of GaSe, $MoS_2$, $MoTe_2$ and hBN were obtained from Sigma-Aldrich. Flakes were exfoliated with adhesive tape onto PDMS stamps (Gel-Pak) fixed to glass slides, and suitable flakes were picked out on the stamps under the 10× objective of M-DASH before transfer.

## 5.2 Transfer procedure

The glass slide with the PDMS stamp was mounted on the XYZ stage, and the target substrate was held on the vacuum holder at 25 °C. The stamp was aligned with the target under the 20× objective and lowered until it first touched. The substrate was then heated to 80 °C, and the stamp was lowered further until the contact front had passed the flake. Finally, the heater was switched off and the stamp was raised slowly as the substrate cooled, so that the stamp peeled away and left the flake on the substrate.

## 5.3 Force and temperature recording

An ESP32 microcontroller read the force sensor and displayed the value in real time. The substrate temperature was measured with a K-type thermocouple in the holder, and its stability at 80 °C was checked by logging the thermocouple for 3 min. Lateral drift during heating from 25 to 80 °C was measured by following a marker in the live camera image, with the image scale calibrated against a stage micrometer.

## 5.4 Flake classification

Flakes were segmented with a single-class YOLOv8n-seg network trained on 90 hand-annotated micrographs. For each segmented flake, we computed a 24-dimensional feature vector made up of the mean and standard deviation of the RGB channels, the HSV components and the CIELAB coordinates ($L^*$, lightness; $a^*$, green–red axis; $b^*$, blue–yellow axis), the normalized RGB chromaticity, and the red, green and blue contrast relative to the local substrate. Classification used a support vector machine with an RBF kernel, and the thickness range of each class was set from AFM measurements on 50 flakes. All images were taken with a fixed LED current, exposure and white balance.

## 5.5 Heterostructure preparation

Au nanoparticles (80 nm, Sigma-Aldrich) were dispersed in IPA and spin-coated onto PDMS stamps, and GaSe was then exfoliated onto the same stamps. CuO nanowires (~200 nm in diameter) were grown by thermal oxidation, dispersed in IPA and spin-coated onto $SiO_2$/Si substrates, and single nanowires were located by optical microscopy before transfer. For the $MoS_2$/GaSe stack, $MoS_2$ was first transferred onto $SiO_2$/Si, and GaSe was transferred on top of it in a second step. The 3D/2D samples used $SiO_2$ as well as Au and Ag films deposited on $SiO_2$ by thermal evaporation. All transfers followed the procedure in Section 5.2.

## 5.6 Device fabrication and measurement

Source and drain electrodes with gaps of 20 µm were patterned on $SiO_2$, and flakes were transferred across the gap with M-DASH. The encapsulated device was made by three transfers in sequence: bottom hBN, GaSe and top hBN. *I–V* curves were recorded at room temperature with a source meter, in the dark and under 532 nm illumination.

## 5.7 Characterization

Bright-field and dark-field optical images were recorded with an Olympus microscope. AFM images were acquired with an Oxford Instruments system in tapping mode, and thicknesses were read from line profiles across flake edges. FESEM images and EDX maps were recorded with a ZEISS microscope.

## Author contributions

A.S. and S.D. developed the transfer system, and N.S. developed the force-sensing module. B.C. developed the machine-learning workflow for flake identification and thickness classification. S.D. fabricated the devices and carried out the experimental measurements, with the photodetector measurements performed by S.P. M.P. contributed to data interpretation and edited the manuscript. S.D. wrote the original draft of the manuscript. R.M. supervised the project, contributed to validation and visualization, and reviewed and edited the manuscript.

## Acknowledgements

R.M. acknowledges financial support from the Indian Institute of Technology Guwahati (IIT Guwahati). The authors thank the Department of Physics and the Central Instruments Facility (CIF), IIT Guwahati, for access to the AFM, FESEM and EDX facilities.

## References

1. Geim, A.K. and Grigorieva, I.V., 2013. Van der Waals heterostructures. *Nature*, *499*(7459), pp.419-425.

2. Novoselov, K.S., Mishchenko, A., Carvalho, A. and Castro Neto, A.H., 2016. 2D materials and van der Waals heterostructures. *Science*, *353*(6298), p.aac9439.

3. Liu, Y., Weiss, N.O., Duan, X., Cheng, H.C., Huang, Y. and Duan, X., 2016. Van der Waals heterostructures and devices. *Nature Reviews Materials*, *1*(9), p.16042.

4. Jariwala, D., Marks, T.J. and Hersam, M.C., 2017. Mixed-dimensional van der Waals heterostructures. *Nature Materials*, *16*(2), pp.170-181.

5. Liu, Y., Huang, Y. and Duan, X., 2019. Van der Waals integration before and beyond two-dimensional materials. *Nature*, *567*(7748), pp.323-333.

6. Liu, Y., Guo, J., Zhu, E., Liao, L., Lee, S.J., Ding, M., Shakir, I., Gambin, V., Huang, Y. and Duan, X., 2018. Approaching the Schottky–Mott limit in van der Waals metal–semiconductor junctions. *Nature*, *557*(7707), pp.696-700.

7. Purdie, D.G., Pugno, N.M., Taniguchi, T., Watanabe, K., Ferrari, A.C. and Lombardo, A., 2018. Cleaning interfaces in layered materials heterostructures. *Nature Communications*, *9*(1), p.5387.

8. Pizzocchero, F., Gammelgaard, L., Jessen, B.S., Caridad, J.M., Wang, L., Hone, J., Bøggild, P. and Booth, T.J., 2016. The hot pick-up technique for batch assembly of van der Waals heterostructures. *Nature Communications*, *7*(1), p.11894.

9. Frisenda, R., Navarro-Moratalla, E., Gant, P., Pérez De Lara, D., Jarillo-Herrero, P., Gorbachev, R.V. and Castellanos-Gomez, A., 2018. Recent progress in the assembly of nanodevices and van der Waals heterostructures by deterministic placement of 2D materials. *Chemical Society Reviews*, *47*(1), pp.53-68.

10. Somphonsane, R., Buapan, K. and Ramamoorthy, H., 2024. Advances in 2D material transfer systems for van der Waals heterostructure assembly. *Applied Sciences*, *14*(14), p.6341.

11. Castellanos-Gomez, A., Buscema, M., Molenaar, R., Singh, V., Janssen, L., Van Der Zant, H.S. and Steele, G.A., 2014. Deterministic transfer of two-dimensional materials by all-dry viscoelastic stamping. *2D Materials*, *1*(1), p.011002.

12. Zhao, Q., Wang, T., Ryu, Y.K., Frisenda, R. and Castellanos-Gomez, A., 2020. An inexpensive system for the deterministic transfer of 2D materials. *Journal of Physics: Materials*, *3*(1), p.016001.

13. Buapan, K., Somphonsane, R., Chiawchan, T. and Ramamoorthy, H., 2021. Versatile, low-cost, and portable 2D material transfer setup with a facile and highly efficient DIY inert-atmosphere glove compartment option. *ACS Omega*, *6*(28), p.17952.

14. Rosser, D., Fryett, T., Saxena, A., Ryou, A. and Majumdar, A., 2020. High-precision local transfer of van der Waals materials on nanophotonic structures. *Optical Materials Express*, *10*(2), pp.645-652.

15. Lin, Z., Han, L., He, J., Fan, X., Zhang, T., Li, X., Dong, B. and Zhao, K., 2026. Batch-fabricated PDMS templates for the robotic transfer of 2D materials. *Applied Physics Letters*, *128*(10).

16. Hemnani, R.A., Tischler, J.P., Carfano, C., Maiti, R., Tahersima, M.H., Bartels, L., Agarwal, R. and Sorger, V.J., 2019. 2D material printer: a deterministic cross contamination-free transfer method for atomically layered materials. *2D Materials*, *6*(1), p.015006.

17. Toyoda, S., Uwanno, T., Taniguchi, T., Watanabe, K. and Nagashio, K., 2019. Pinpoint pick-up and bubble-free assembly of 2D materials using PDMS/PMMA polymers with lens shapes. *Applied Physics Express*, *12*(5), p.055008.

18. Chen, L., Lin, C., Shi, D., Huang, X., Zheng, Q., Nie, J. and Ma, M., 2023. Fully automatic transfer and measurement system for structural superlubric materials. *Nature Communications*, *14*(1), p.6323.

19. Onodera, M., Ataka, M., Zhang, Y., Moriya, R., Watanabe, K., Taniguchi, T., Toshiyoshi, H. and Machida, T., 2024. Dry transfer of Van der Waals junctions of Two-Dimensional materials onto patterned substrates using plasticized Poly (Vinyl Chloride)/Kamaboko-Shaped polydimethylsiloxane. *ACS Applied Materials & Interfaces*, *16*(45), p.62481.

20. Li, X., He, J., Liu, H., Liu, X., Wu, Z., Li, J., Zhao, K., Li, S., Sun, X., Fan, X. and Xiong, Z., 2026. An AI-driven robotic system for two-dimensional hetero-assemblies. *Nature Sensors*, pp.1-12.

21. Masubuchi, S., Morimoto, M., Morikawa, S., Onodera, M., Asakawa, Y., Watanabe, K., Taniguchi, T. and Machida, T., 2018. Autonomous robotic searching and assembly of two-dimensional crystals to build van der Waals superlattices. *Nature Communications*, *9*(1), p.1413.

22. Mannix, A.J., Ye, A., Sung, S.H., Ray, A., Mujid, F., Park, C., Lee, M., Kang, J.H., Shreiner, R., High, A.A. et al., 2022. Robotic four-dimensional pixel assembly of van der Waals solids. *Nature Nanotechnology*, *17*(4), pp.361-366.

23. Dias, B.S., Dziobek-Garrett, R., Mentasti, G., Gupta, A., Lambertz, A., Alarcon-Llado, E., Schall, P., Bliem, R. and van de Groep, J., 2026. Large-Area Deterministic Stamping of 2D Materials on Arbitrarily Patterned Surfaces. *arXiv preprint arXiv:2603.04623*.

24. Blake, P., Hill, E.W., Castro Neto, A.H., Novoselov, K.S., Jiang, D., Yang, R., Booth, T.J. and Geim, A.K., 2007. Making graphene visible. *Applied Physics Letters*, *91*(6), p.063124.

25. Masubuchi, S., Watanabe, E., Seo, Y., Okazaki, S., Sasagawa, T., Watanabe, K., Taniguchi, T. and Machida, T., 2020. Deep-learning-based image segmentation integrated with optical microscopy for automatically searching for two-dimensional materials. *npj 2D Materials and Applications*, *4*(1), p.3.

26. Saito, Y., Shin, K., Terayama, K., Desai, S., Onga, M., Nakagawa, Y., Itahashi, Y.M., Iwasa, Y., Yamada, M. and Tsuda, K., 2019. Deep-learning-based quality filtering of mechanically exfoliated 2D crystals. *npj Computational Materials*, *5*(1), p.124.

27. Uslu, J.L., Nekrasov, A., Hermans, A., Beschoten, B., Leibe, B., Waldecker, L. and Stampfer, C., 2025. MaskTerial: a foundation model for automated 2D material flake detection. *Digital Discovery*, *4*(12), pp.3744-3752.

28. Jocher, G., Chaurasia, A. and Qiu, J., 2023. Ultralytics YOLOv8, version 8.0.0 [software]. Available at: https://github.com/ultralytics/ultralytics.

29. Veisi, H., 2023. Introduction to SVM. In *Learning with fractional orthogonal kernel classifiers in support vector machines: Theory, algorithms and applications* (pp. 3-18).

30. Meitl, M.A., Zhu, Z.T., Kumar, V., Lee, K.J., Feng, X., Huang, Y.Y., Adesida, I., Nuzzo, R.G. and Rogers, J.A., 2006. Transfer printing by kinetic control of adhesion to an elastomeric stamp. *Nature Materials*, *5*(1), pp.33-38.

31. Wu, J., Huang, W., Ali, A., Chen, Y., Stavrou, E., Xie, Z., Zhong, J. and Karki, K.J., 2026. 2D $MoS_2$/Au Interfaces for Enhanced Opto–Electronic Response With Sub-Bandgap Photons. *Advanced Optical Materials*, p.e71787.

32. Pramanik, M., Sinha, P., Singha, A. and Das, K., 2025. Enhanced near-infrared photodetection via exciton–plasmon coupling in Ag nanoparticle decorated $MoS_2$/Si-nanowire hybrid. *Journal of Applied Physics*, *138*(1).

33. Um, D.S., Lee, Y., Lim, S., Park, S., Lee, H. and Ko, H., 2016. High-performance $MoS_2$/CuO nanosheet-on-one-dimensional heterojunction photodetectors. *ACS Applied Materials & Interfaces*, *8*(49), pp.33955-33962.

34. Huo, J., Zou, G., Xiao, Y., Sun, T., Feng, B., Shen, D., Lin, L., Wang, W., A, Z. and Liu, L., 2023. High-performance 1D–2D CuO/$MoS_2$ photodetectors enhanced by femtosecond laser-induced contact engineering. *Materials Horizons*, *10*(2), pp.524-535.

35. Hu, P., Wen, Z., Wang, L., Tan, P. and Xiao, K., 2012. Synthesis of few-layer GaSe nanosheets for high-performance photodetectors. *ACS Nano*, *6*(7), pp.5988-5994.

36. Zhao, Q., Frisenda, R., Gant, P., Perez de Lara, D., Munuera, C., Garcia-Hernandez, M., Niu, Y., Wang, T., Jie, W. and Castellanos-Gomez, A., 2018. Toward air stability of thin GaSe devices: avoiding environmental and laser-induced degradation by encapsulation. *Advanced Functional Materials*, *28*(47), p.1805304.

37. Pramanik, M., Bera, A., Karmakar, S., Sinha, P., Singha, A. and Das, K., 2024. High-performance broadband self-driven photodetector based on $MoS_2$/$Cs_2CuBr_4$ heterojunction. *ACS Applied Materials & Interfaces*, *16*(29), pp.38260-38268.

38. Yang, Z., Albrow-Owen, T., Cai, W. and Hasan, T., 2021. Miniaturization of optical spectrometers. *Science*, *371*(6528), p.eabe0722.

39. Yoon, H.H., Fernandez, H.A., Nigmatulin, F., Cai, W., Yang, Z., Cui, H., Ahmed, F., Cui, X., Uddin, M.G., Minot, E.D. and Lipsanen, H., 2022. Miniaturized spectrometers with a tunable van der Waals junction. *Science*, *378*(6617), pp.296-299.

40. Lone, R.H., Gaonkar, S., Kumar, B.M. and Kannan, E.S., 2025. Manipulation of trions to enhance the excitonic emission in monolayer p-$MoS_2$ and its hetero-bilayer by reverse charge injection. *Nanoscale*, *17*(3), pp.1473-1483.

41. Pramanik, S., Sahoo, R., Mondal, A., Saha, T., Bag, A., Shivakumar, V.B. and Maiti, R., 2026. 2D GaSe-Based Single-Pixel Spectrometer via Electro-Optical Barrier Co-Modulation. *arXiv preprint arXiv:2605.20375*.

42. Maiti, R., Saadi, M.A.S.R., Amin, R., Ozcelik, V.O., Uluutku, B., Patil, C., Suer, C., Solares, S. and Sorger, V.J., 2021. Strain-induced spatially resolved charge transport in 2H-$MoTe_2$. *ACS Applied Electronic Materials*, *3*(9), pp.3781-3788.

43. Das, P., Maiti, R., Barman, P., Ray, S.K. and Bhaktha, S.B.N., 2015. Mono- to few-layered graphene oxide embedded randomness assisted microcavity amplified spontaneous emission source. *Nanotechnology*, *27*(5), p.055201.

44. Maiti, R., Patil, C., Hemnani, R., Miscuglio, M., Amin, R., Ma, Z., Chaudhary, R., Johnson, C., Bartels, L., Agarwal, R. and Sorger, V.J., 2019. Loss and coupling tuning via heterogeneous integration of $MoS_2$ layers in silicon photonics. *Optical Materials Express*, *9*, pp.751-759.

45. Maiti, R., Patil, C., Saadi, M.A.S.R., Xie, T., Azadani, J.G., Uluutku, B., Amin, R., Briggs, A.F., Miscuglio, M., Van Thourhout, D. and Solares, S.D., 2020. Strain-engineered high-responsivity $MoTe_2$ photodetector for silicon photonic integrated circuits. *Nature Photonics*, *14*(9), pp.578-584.

46. Ma, Z., Kikunaga, K., Wang, H., Sun, S., Amin, R., Tahersima, M., Maiti, R., Miscuglio, M., Dalir, H. and Sorger, V.J., 2020. Compact graphene plasmonic slot photodetector on silicon-on-insulator with high responsivity. *ACS Photonics*, *7*(4), pp.932-940.

47. Liu, M., Yin, X., Ulin-Avila, E., Geng, B., Zentgraf, T., Ju, L., Wang, F. and Zhang, X., 2011. A graphene-based broadband optical modulator. *Nature*, *474*(7349), pp.64-67.

48. Amin, R., George, J.K., Wang, H., Maiti, R., Ma, Z., Dalir, H., Khurgin, J.B. and Sorger, V.J., 2021. An ITO–graphene heterojunction integrated absorption modulator on Si-photonics for neuromorphic nonlinear activation. *APL Photonics*, *6*, p.120801.